\documentclass[%
 reprint,
 amsmath,amssymb,
 aps,
prd, longbibliography
]{revtex4-2}

\usepackage{tikz}
\usepackage[european]{circuitikz}
\usepackage{comment}
\usepackage{amsmath,amssymb,graphicx,xcolor,hyperref,fancyhdr}
\usepackage{xcolor}
\usepackage{graphicx}
\usepackage{dcolumn}
\usepackage{bm}
\usepackage{hyperref}
\usepackage{overpic}
\usepackage[normalem]{ulem}
\usepackage{xfrac}
\usepackage{newtxtext}
\usepackage{newtxmath}

\begin{document}

\preprint{APS/123-QED}
\title{Parametric Amplification in Time-Varying Split-Ring Resonators \\ 
via Exceptional Points of Degeneracy}

\author{Theocharis T. Manassis}
\email{theocharis.manassis@sorbonne-universite.fr}
\author{Guido Valerio}
\author{Theodosios D. Karamanos}

\affiliation{Laboratoire GeePs, Sorbonne Université, CNRS, 75005 Paris, France \\
Laboratoire GeePs, Université Paris-Saclay, CentraleSupélec, CNRS, 91190 Gif-sur-Yvette,
France}

\begin{abstract}
\noindent Time-varying metamaterials and metasurfaces have been proposed as a powerful platform for controlling electromagnetic wave–matter interactions. Their unique properties include strong nonlinear behaviour, nonreciprocal wave propagation, energy exchange between electromagnetic fields and modulation sources, low-loss frequency conversion, and parametric gain which are not found in stationary media. In this work, parametric amplification and frequency mixing in a time-varying Edge-Coupled Split-Ring Resonator (EC-SRR) are investigated. An equivalent circuit model is developed and validated through full-wave numerical simulations, where time modulation is introduced via two integrated varactor diodes connected between the rings of the scatterer. Finally, the operating conditions for parametric amplification are identified through exceptional points of degeneracy and a complementary maximum-energy-transfer analysis, and then parametric amplification is demonstrated in a single time-varying EC-SRR.
\end{abstract}


\maketitle
\section{Introduction}
Time-varying metasurfaces are a new family of artificial media that have gained considerable interest due to their broad range of applications, as the temporal modulation introduces an additional degree of freedom for controlling wave-matter interactions~\cite{Engheta2023, Koutzoglou2026}. Unlike conventional stationary metasurfaces, whose response is only determined by the geometry of their consisting particles and lattice or their material properties, time-varying metasurfaces provide an additional degree of freedom that enables energy exchange between the electromagnetic fields and the modulation source, as well as the coupling between different generated frequency harmonics \cite{caloz2019spacetime,ptitcyn2023tutorial}. This allows for extreme manipulation of the electromagnetic waves, allowing dynamic control of the amplitude, phase, frequency and polarization. As a result, temporal modulation extends the capabilities of conventional metasurfaces, facilitating advanced functionalities, such as dynamic beam steering \cite{zhang2018space,taravati2020full}, programmable reflection and absorption \cite{mostafa2022coherently}, non-reciprocal wave manipulation \cite{sounas2017non,Zang2019}, and filtering and isolation \cite{wu2019isolating}. Furthermore, several applications for time-varying metasurfaces have been investigated, such as frequency mixing \cite{li2023space} and power combining \cite{wang2021space}.

Of particular interest is parametric amplification \cite{asadchy2022, Kovalev2024, kovalev2026}, where energy is transferred from the modulation source to the signal, resulting in amplification without relying on conventional active gain elements and enabling the potential low-noise operation. Parametric amplification has been investigated in photonic time crystals \cite{galiffi2022photonics, zeng2017photonic, Garg2026}, whose periodic modulation opens a momentum bandgap with either growing or decaying modes. 
In periodically time-modulated electromagnetic systems, these operating regions for parametric amplification are commonly identified by formulating the eigenvalue problem, determining the dispersion relation of the eigenfrequencies and locating the regions where they become complex, indicating temporal instability and amplification~\cite{Wang2024,Wang2023}. Alternative formulations based on PT-symmetric time-Floquet systems have also been proposed, where parametric amplification is associated with the breaking of PT symmetry and the emergence of Exceptional Points of Degeneracy (EPD)~\cite{Koutserimpas2018}.

Despite their remarkable capabilities, the theoretical analysis and design of time-varying media remain challenging, as conventional commercial software packages rely on computationally demanding full-wave simulations, while also providing limited tools for modeling time-varying media. Consequently, theoretical frameworks provide an efficient way of characterizing and understanding the electromagnetic response of time-varying structures. In particular, when metasurfaces consist of electrically small individual elements, their electromagnetic response can be effectively described in terms of electric and magnetic multipole moments, thus, establishing a linear relationship between the induced multipole moments and the incident electromagnetic fields. These polarizabilities can be determined using equivalent-circuit models \cite{marques2003comparative}, obtained analytically using Mie theory for small dielectric spheres, or extracted from full-wave simulations, particularly for complex geometries \cite{Karamanos2012,asadchy2014determining}. However, most of these approaches have been developed only for time-invariant particles. Equivalent circuit models, in particular, are well established in the stationary case for metamaterials resonators, such as the Split-Ring Resonators (SRRs), whose equivalent RLC circuit and electromagnetic response, described by the dipole approximation, has been proposed and experimentally validated~\cite{marques2003comparative,pushkar2015design}. 
On the other hand, the scattering response of time-varying particles has been studied mainly  analytically for canonical geometries, namely dielectric spheres, using Mie theory~\cite{asadchy2022, ptitcyn2023floquet}.
Practical implementations of time-varying metasurfaces based on dielectric spheres being difficult and limited, the polarizability calculation or retrieval of more complex and practical time-varying resonators could greatly stimulate further theoretical and applied research, both in microwave and optical regimes. 
This can enable the analysis of the full scattering problem, whereas existing analytical models of parametric amplification in SRR arrays only predict power gain and instability thresholds \cite{Kovalev2024}.

In this work, a new scattering model based on the dipole approximation is proposed for a time-varying Edge-Coupled Split-Ring Resonator (EC-SRR). Time-modulation is introduced into the scatterer via two integrated varactor diodes, that periodically vary the capacitance of the resonator. 
The initial, stationary EC-SRR RLC modeling is, herein, expanded to incorporate the time modulation~\cite{ptitcyn2023tutorial}. Under the assumption of a periodically time-modulated capacitance with an instantaneous response, the induced current is obtained from the voltage across the rings generated by an arbitrary external excitation. The periodic modulation naturally leads to a harmonic expansion of the current and, consequently, to a matrix formulation of the problem enabling the calculation of the harmonic polarizabilities. The formulation further extends the conventional radiation damping correction~\cite{sersic2011magnetoelectric, albaladejo2010radiative} to the time-varying case, ensuring energy conservation in the electromagnetic response of the scatterer. The proposed model is validated against rigorous full-wave time-domain simulations and accurately reproduces the electromagnetic response while greatly reducing the computational time, enabling system modeling and efficient optimization of time-varying metasurfaces. Unlike previous attempts, here we reconstruct semi-analytically the scattering behavior of time-varying particles of non-canonical shapes, realized with common metamaterial resonators.
The proposed model can be effectively applied to other realistic time-varying resonators, if their RLC model is known or can be set up.
\begin{figure}[t]
\hspace*{-4mm}
\vspace{-2mm}
\includegraphics[scale=0.75]{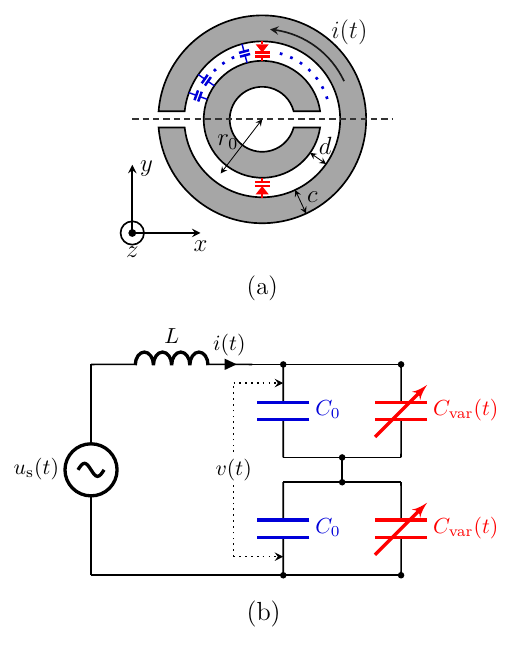}
\caption{(a) Geometry of the time-varying EC-SRR, where $r_0 = 2.3$ mm, $c = 0.8$ mm and $d = 0.2$ mm. All metallic parts are considered, in this work, as PEC. The origin of the axes O(0,0,0) is placed at the center of the EC-SRR. (b) The RLC equivalent circuit of the resonator under study.\vspace{-2mm}}
\label{fig:scatterer}
\end{figure}

Based on this theoretical model, the conditions and regions for which parametric amplification can occur are identified. 
Here two complementary approaches are used. The first is based on the theory of EPD in a single time-periodic LC circuit~\cite{Kazemi2019}. EPDs occur when two or more eigenfrequencies of the system coalesce into a single one, resulting into high sensitivity to any perturbation \cite{Kazemi2019, Zheng2022}. The second approach is based on a maximum energy-transfer condition, occurring at zeros of the determinant of the system's matrix.
Under certain approximations, this can be solved analytically, and its predictions are shown to coincide with those obtained from the EPD based analysis. Finally, the amplified radiation is validated via the proposed dipole scattering model, thus, certifying the capability of a time-varying EC-SRR for parametric amplification, as well as the practicality of our model for the describing novel phenomena related to time-varying media. \vspace{-5mm}
\section{Dipole approximation for \\ a time-varying SRR} \vspace{-2mm}
\subsection{Theoretical Formulation} \vspace{-2mm}
In Fig.~\ref{fig:scatterer}, the time-modulated EC-SRR is illustrated, featuring two circular metallic split rings of uniform thickness $c$. This scatterer in the stationary, non-modulated case is known for its bianisotropic behaviour which creates a strong displacement current due to the gaps along each ring. In order to modulate the SRR, the rings are connected by two modulated capacitors, i.e. varactor diodes, placed perpendicularly along the $y-$axis. 
Since the EC-SRR is electrically small, its electromagnetic response can be accurately described in terms of equivalent electric and magnetic dipole moments. Consequently, the present analysis is accurate when the largest dimension of the scatterer remains significantly smaller than the operating wavelength, typically below $\lambda/5$. 
Using this dipole approximation, the scattered fields of an EC-SRR can be modeled by two electric dipole moments $p_x$, $p_y$ and a magnetic dipole moment $m_z$ \cite{marques2003comparative,solymar2009waves}. Due to the geometry of the particle, the induced dipoles are connected with the incident fields on the particle via five non-zero polarizabilities $\alpha_{\rm ee}^{xx}, \alpha_{\rm ee}^{yy}, \alpha_{\rm em}^{zy}, \alpha_{\rm me}^{zy} \,\,\text{and}\,\,  \alpha_{\rm mm}^{zz} $, as \cite{marques2003comparative}
\begin{equation}\label{moment-polarizabilities}
\begin{bmatrix} p_x \\ p_y \\ c_0^{-1}m_z \end{bmatrix} = \begin{bmatrix} \alpha_{\rm ee}^{xx} & 0 & 0 \\ 0 & \alpha_{\rm ee}^{yy} & \alpha_{\rm em}^{yz} \\ 0 & \alpha_{\rm me}^{zy} & \alpha_{\rm mm}^{zz} \end{bmatrix} \begin{bmatrix} \varepsilon_0 E_{x,{\rm i}} \\ \varepsilon_0 E_{y,{\rm i}} \\ c_0^{-1} H_{z,{\rm i}} \end{bmatrix},
\end{equation}
where $E_{x,{\rm i}}$, $E_{y,{\rm i}}$, and $H_{z,{\rm i}}$ denote the incident electric and magnetic field components, respectively, at the incident frequency $\omega_0$.
To calculate the polarizabilities above, the particle is modeled, herein, with an equivalent RLC-circuit, as shown in Fig.\ref{fig:scatterer}(b). Each capacitance branch consists of a static capacitance $C_0$ (the capacitance between the rings in the absence of varactors) estimated by approximating the adjacent ring sections as parallel microstrips, and a time-varying capacitance due to the varactor $C_\text{\rm var}$ placed in parallel to $C_0$. The scatterer is modeled as a series connection of two halves of the SRR, so the use of two varactors is necessary for the analysis to hold. The total capacitance is, therefore, the sum of two terms; $C_{\rm t}(t) = \frac{1}{2} \left[C_0 + C_{\rm var}(t)\right]$. As the capacitance of a varactor can be expressed as the sum of constant and a modulated component, 
the total capacitance of the time-modulated EC-SRR is expressed as $C_{\rm t}(t) = \frac{1}{2} C_\text{s} [1 + M\cos(\omega_{\rm mod} t)]$, where the modulation type is assumed to be cosinusoidal. Additionally, $\omega_{\rm mod}$ is the modulation frequency, $M$, the modulation strength value, and $C_{\rm s}$ the stationary capacitance consisting of the capacitance of the half ring, $C_0$, and the constant capacity of the varactor. Moreover, the inductance of the system $L$ is calculated using an equivalent ring with a mean radius $r_0$ and the same conductor width $c$ as the original rings \cite{marques2003comparative}. For the unmodulated case ($M=0$) the EC-SRR exhibits a resonance by the equivalent capacitance and inductance at $\omega_{\mathrm{r}}^2 = {2}/(L C_{\rm s})$.
Using the known governing differential equation, $u_\text{s}(t) = R\,i(t) + L \partial i(t)/\partial t + v(t)$, of an RLC equivalent it is possible to expand the stationary model created in \cite{marques2003comparative} to incorporate dynamic time variations, 
with $v(t)$ being the voltage on the total capacitance $C_\text{t}$. Finally, the losses are, herein, neglected, i.e. $R=0$.

In this case, a frequency domain relation can be formulated between the current $I(\Omega)$ and the capacitance voltage $V(\Omega)$ \cite{ptitcyn2023tutorial}, namely \vspace{-2mm}
\begin{equation}
I(\Omega) = \frac{\mathrm{j} \Omega}{2\pi} \int_{-\infty}^{+\infty} C_{\rm t}(\omega, \Omega-\omega) \, V(\omega) \, d\omega.\vspace{-1mm} 
\label{eq:I_t}
\end{equation}
Assuming that the periodic time-modulation is instantaneous, i.e., frequency dispersion is absent, the time-varying capacitance is expressed as a series of harmonics \cite{ptitcyn2023tutorial}, or \vspace{-2mm} 
\begin{equation}
C_{\rm t}(t) = \sum_{m=-\infty}^{+\infty} \hat{c}(m) e^{\,\mathrm{j} m \omega_{\rm mod} t},\vspace{-1mm} 
\label{eq:C_t}
\end{equation}
%
where, due to the cosinusoidal dependence of $C_{\rm t} (t)$ as defined above, the only non-zero terms of \eqref{eq:C_t} are $\hat{c}(0) = C_{\rm s}/2$ and $\hat{c}(1) = \hat{c}(-1) = MC_{\rm s}/4$, yielding a discrete Fourier spectrum. Assuming a time-harmonic excitation of the EC-SRR, the voltage on the capacitance can be expressed as an expansion of exponential functions as\vspace{-2mm}
\begin{equation}
v(t) = \Re\mathrm{e} \Bigg\{ \sum_{n=-\infty}^{+\infty} V_n \, e^{\,\mathrm{j} \Omega_n t} \Bigg\},\vspace{-1mm}
\label{eq:v_t}
\end{equation}
with $\Omega_n = \omega_0 \pm n \omega_{\rm mod}$, which, in turn, along with \eqref{eq:C_t}, allows the current \eqref{eq:I_t} to be written in discrete form~\cite{ptitcyn2023tutorial} as a series, or\vspace{-0mm}
%
%
\begin{equation}
I_l = \hspace{-2mm}\sum_{\substack{m,\,n \\ m+n=l}} \hspace{-1mm} \mathrm{j}\big[\omega_0 + (n+m)\omega_{\rm mod}\big]\hat{c}(m)V_n \,
\Rightarrow \, \mathbf{I} = \mathrm{j}[\Omega][A]\mathbf{V}
\label{eq:Il}
\end{equation}
%
%
\noindent where $[\Omega]$ is a diagonal matrix containing the harmonics $\Omega_n$,
and $[A]$ is a tridiagonal Toeplitz matrix formed from the Fourier coefficients $\hat{c}(m)$ in \eqref{eq:C_t}, with $\hat{c}(0)$ on the main diagonal and $\hat{c}(\pm 1)$ on the adjacent diagonals.
In the frequency domain, using the current and voltage relation, together with the circuit equation, the current in \eqref{eq:Il} can be rewritten as\vspace{-1mm}
\begin{equation}
\mathbf{I} = -\mathrm{j} \left[\Omega\right]\left[K\right]^{-1}\mathbf{U}_s\vspace{-1mm}
\label{eq:Il2}
\end{equation}
where $\mathbf{U}_s$ is the vector of the 
excitation harmonics.
The matrix $[K]$ is \vspace{-3mm}
%
\begin{equation}
\resizebox{0.9\linewidth}{!}{%
$\begin{bmatrix} K \end{bmatrix} \hspace{-0.4mm}=\hspace{-0.4mm}
\begin{bmatrix}
\Omega_{-N}^2 L - q_{11} & -q_{12} & \cdots & -q_{1n} \\
-q_{12} & \Omega_{1-N}^2 L - q_{22} & \cdots & -q_{2n} \\
\vdots & \vdots & \ddots & \vdots \\
-q_{1n} & -q_{2n} & \cdots & \Omega_{N}^2 L - q_{nn}
\end{bmatrix}$}\vspace{-0mm}
\label{eq:K}
\end{equation}
%
with $q_{ij}$ being the entries of $[A]^{-1}$, which can be found analytically owing to its tridiagonal structure,
so that $[K] = L[\Omega]^2 - [A]^{-1}$.
It should be noted that a finite truncation of harmonics must be performed, introducing a negligible inaccuracy, provided that the number of harmonics considered is large enough.

Having determined the dependence of the current harmonics on the external excitation, the polarizability tensors can be derived by considering separately the responses to magnetic and electric field excitations (see Appendix~\ref{sec:polariz_deriv}), following an approach similar to that presented in \cite{marques2003comparative}. This procedure results in the five non-zero polarizabilities also introduced in \eqref{moment-polarizabilities}, which now span the range of generated harmonics:
\vspace{-2mm}
\begin{subequations}
\begin{align}
[\alpha^{xx}_{\rm ee}] &= \frac{16}{3} \, r_{\rm ext}^3 \,\mathbb{I},\\
[\alpha^{yy}_{\rm ee}] &= [\alpha^{xx}_{\rm ee}] - \frac{16 \, d_{\rm eff}^2}{\varepsilon_0 \, \pi^2 } [K]^{-1},
\\
[\alpha^{yz}_{\rm em}] &= \mathrm{j}\, 4  \, \eta_0 \, r_0^2 \, d_{\rm eff} \left[K\right]^{-1}\left[\Omega\right],\\
[\alpha^{zy}_{\rm me}] &= - \mathrm{j} \,4  \, \eta_0 \, r_0^2 \, d_{\rm eff} \, [\Omega] \, [K]^{-1},\\
\left[\alpha^{zz}_{\rm mm}\right] &= - \mu_0 \, \pi^2 \, r_0^4\left[\Omega\right]\left[K\right]^{-1}\left[\Omega\right],
\end{align}\label{eq:pol}
\end{subequations}\vspace{-0mm}
\noindent where $\mathbb{I}$ is the identity matrix, $r_{\rm ext} = r_0+{d}/{2}+c$ is the exterior radius and $d_{\rm eff} = c + d$. If there is no modulation ($M=0$) then the polarizabilities will be equal to those in \cite{marques2003comparative}. 
It is also worth mentioning, that the system under study does not satisfy the Onsager-Casimir symmetry relations, as $\alpha^{yz}_{\rm em} \neq -\alpha^{zy}_{\rm me}$, which impose the anti-symmetric correspondence between the magnetoelectric coupling terms in passive, time-invariant reciprocal structures.

The polarizabilities calculated in \eqref{eq:pol} stem from a quasi-static approximation \cite{marques2003comparative} and, thus, do not satisfy the law of energy conservation for the system. For passive scatterers, this requirement is known as the Sipe–Kranendonk condition, which enforces energy conservation by requiring the absorbed and scattered powers to be equal. The same conservation principle holds for time-varying systems. For the stationary case the corresponding correction has been reported in \cite{sersic2011magnetoelectric, albaladejo2010radiative}. Importantly, this pumped energy does not need to be introduced as a separate term, but is already present in the induced dipole moments derived above, and it is therefore already included in the absorbed and radiated power calculated from them. In order to correctly add the radiation term into the quasi-static polarizabilities calculated in \eqref{eq:pol}, we define 
a larger $3(2N+1)\times3(2N+1)$ polarizability matrix, with $N$ being the number of retained harmonics on each side of the central frequency, and each sub-block being a $3 \times 3$ matrix found from the analysis of the time-varying equivalent circuit in \eqref{eq:pol} in the previous section. After a proper rearrangement of the elements: 
\begin{subequations}\label{eq:a_expansion}
\begin{equation}
[{\alpha}] \hspace{-0.7mm} = \hspace{-0.7mm}
\left[
\resizebox{0.74\linewidth}{!}{%
$\begin{array}{ccc|ccc|ccc|ccc}
 & & & & & & & & & & & \\[-2pt]
 & \bar{\bar{\alpha}}_{-N,-N} & & & \bar{\bar{\alpha}}_{-N,-N+1} & & 
  & \cdots & & & \bar{\bar{\alpha}}_{-N,N} & \\[-2pt]
 & & & & & & & & & & & \\[4pt]
\hline
 & & & & & & & & & & & \\[-2pt]
 & \bar{\bar{\alpha}}_{-N+1,-N} & & 
  & \bar{\bar{\alpha}}_{-N+1,-N+1} & & 
  & \cdots & & & \bar{\bar{\alpha}}_{-N+1,N} & \\[-2pt]
 & & & & & & & & & & & \\[4pt]
\hline
 & & & & & & & & & & & \\[-2pt]
 & \vdots & & & \vdots & & 
  & \ddots & & & \vdots & \\[-2pt]
 & & & & & & & & & & & \\[4pt]
\hline
 & & & & & & & & & & & \\[-2pt]
 & \bar{\bar{\alpha}}_{N,-N} & & 
  & \bar{\bar{\alpha}}_{N,-N+1} & & 
  & \cdots & & & \bar{\bar{\alpha}}_{N,N} & \\[-2pt]
 & & & & & & & & & & & 
\end{array}$}
\right], 
\end{equation}
\begin{equation}
\text{with}\quad 
\bar{\bar{\alpha}}_{i,j} =
\begin{bmatrix}
\alpha^{xx}_{{\rm ee},(i,j)} & 0 & 0 \\
0 & \alpha^{yy}_{{\rm ee},(i,j)} & \alpha^{yz}_{{\rm em},(i,j)} \\
0 & \alpha^{zy}_{{\rm me},(i,j)} & \alpha^{zz}_{{\rm mm},(i,j)}
\end{bmatrix},
\end{equation}
\begin{equation}\notag
\text{and}\quad \{i,j\} = \{-N,-N+1,...,N-1, N\}
\end{equation}
\end{subequations}
The resulting matrix contains all polarizability tensors for the frequencies considered, along with their mutual coupling induced by the time modulation. To incorporate the damping term, we use the respective quasi-static polarizability matrix $[\alpha]_{\rm st}$ in the form of \eqref{eq:a_expansion} to  yield the dynamic polarizability matrix as (see Appendix~\ref{sec:radiation_damping}) \vspace{-5mm}
%
%


\begin{equation}
\begin{split}
[\alpha]_{\rm dyn}^{-1} = [\alpha]_{\rm st}^{-1} &+\frac{\mathrm{j}}{6 \pi} [k^3]^{'} \Rightarrow\\
[\alpha]_{\rm dyn} &= \left(\mathbb{I} + \frac{\mathrm{j}}{6 \pi}[\alpha]_{\rm st} [k^3]^{'}\right)^{-1}[\alpha]_{\rm st},
\end{split}
\label{eq:dumping}
\end{equation}
with $[k^3]^{'} = [k^3]\otimes\mathbb{I}_3$, $\otimes$ being the Kronecker product 
and $[k^3]$ a diagonal matrix containing the cube of the wavenumber of each harmonic.
Note that the right-side form of \eqref{eq:dumping} avoids the computation of singular matrices. The effective resistance that is added with the introduction of radiation losses will result to a Lorentzian-like frequency dispersion distribution centered around the resonance of the stationary resonator $\omega_{\rm r}$.
\vspace{-4mm}
%
%
%
\subsection{Validation and Frequency multiplexing}
\begin{figure}[htbp]
  \centering
  \vspace{-2mm}
  \hspace*{-4mm}
  \includegraphics[scale=1.0]{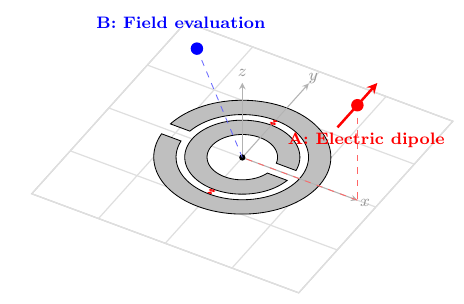}
  \caption{Simulation setup. The electric dipole source is placed at $A(a,0,a)$, with $a=1$ cm, while the scattered field is evaluated at $B(-b,b,0)$, with $b=3.54\,r_0$.}
  \label{fig:simulation_setup}
\end{figure}

\vspace{-2mm}
%
%
%
The proposed model is validated against full-wave simulations performed with the time-domain finite-element method (TD-FEM) solver of COMSOL Multiphysics~\cite{comsol63}. To emulate the time-varying capacitance of the varactors, two SMD-like capacitors are designed using a dielectric with a periodically varying electric permittivity, $\varepsilon=\varepsilon_{\rm s}[1+w\cos(\omega_{\rm mod}t)]$, where $\varepsilon_{\rm s}$ is the static permittivity and $w=MC_{\rm s}/C_{\rm var}$ denotes the modulation strength. Afterwards, the modulated capacitors are placed between the rings of the EC-SRR, as depicted in Fig.\ref{fig:scatterer}. The dimensions of the EC-SRR under study are the same as in Fig.\ref{fig:scatterer}.
The modulated capacitance is initially estimated via the parallel-plate capacitor expression and is then refined using the AC/DC solver of COMSOL to obtain a more accurate value, which is subsequently incorporated into the transient model. The scatterer is excited by a $y$-oriented elementary electric dipole located at the point $A$ in the $zx$ plane, while the scattered field is evaluated at the observation point $B$ in the $xy$ plane, which remains in the near field to reduce computation time, as illustrated in Fig.~\ref{fig:simulation_setup}. The excitation is a modulated Gaussian pulse centered at $f_{\rm c}=4.5$ GHz with a spectral deviation of $\sigma=1.5f_{\rm c}/(2\pi)$.

Following that, two different modulation regimes are tested, herein; (a) a fast modulation frequency, $\omega_{\rm mod} = 2\pi f_{\rm c}/3$ and (b) a slow one, $\omega_{\rm mod} = 2\pi f_{\rm c}/10$. The time-modulated electric permittivity of the added capacitors is set as $\varepsilon_{\rm s} = 10$ and $w=0.5$, resulting in a total modulation strength $M = 0.125$ for the system. Finally, in order to validate the two cases, the scattered field is calculated \cite{Jackson} at the observation point $B$, shown in Fig.\ref{fig:simulation_setup}, and, then, is normalized by the spectral maximum amplitude of the incident field at $B$, as\vspace{-1.5mm}
\begin{equation}
|\hat{E}_{\mathrm{sc}}(f)| = \frac{|E_{\mathrm{sc}}(f)|}{\max_f\big\{|E_{\mathrm{i}}(f)|\big\}}.
\end{equation}
For the numerical simulations, the incident field is obtained from an additional simulation of the empty computational domain and is used both to extract the scattered field and to normalize the results of the simulations. 


\begin{figure}[ht]
\centering
\begin{overpic}[width=1\linewidth]{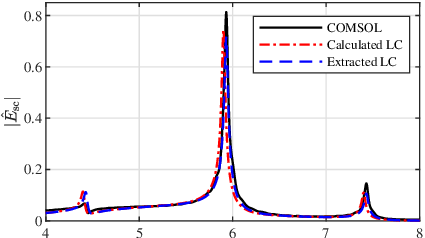}
 \put(13,51){\fontsize{9.5}{10.5}\selectfont\bfseries (a)}
\end{overpic}
\vspace{-1mm}

\begin{overpic}[width=1\linewidth]{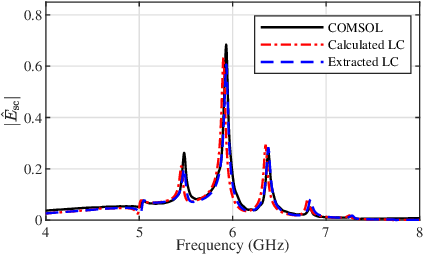}
 \put(13,54.5){\fontsize{9.5}{10.5}\selectfont\bfseries (b)}
\end{overpic}

\vspace{-2mm}\caption{Comparison of the circuit equivalent against numerical simulation under (a) Fast modulation and (b) Slow modulation regime.\vspace{-5mm}}
\label{fig:Camparison}
\end{figure}
Fig.~\ref{fig:Camparison} compares the proposed model with the full-wave numerical simulations, with the LC values of the EC-SRR calculated either via circuit formulas \cite{marques2003comparative} or extracted via the AC/DC solver.
The proposed model employing the theoretically calculated inductance and capacitance values \cite{marques2003comparative} exhibits a slight frequency shift and a small amplitude deviation right at the resonance and its harmonics with respect to the numerical results. This frequency shift originates from the miscalculation of the equivalent LC values, which may be affected by parasitic capacitances, the resonator geometry, and the presence of the time-modulated capacitor. The proposed model with the extracted LC values, however, very closely follows the numerical results with only the small amplitude deviation remaining.
It should be stressed that the computational cost of the numerical simulations is substantially higher. Each COMSOL simulation in Fig.~\ref{fig:Camparison} required approximately $100$ hours on a workstation equipped with an Intel Core\textsuperscript{\texttrademark} Ultra 9 Processor 285 and $128$ GB of RAM, whereas the proposed equivalent-circuit model produced the corresponding results in approximately 1 minute.

\begin{figure}[ht]
\centering
\vspace{-2mm}
\includegraphics[width=1\linewidth]{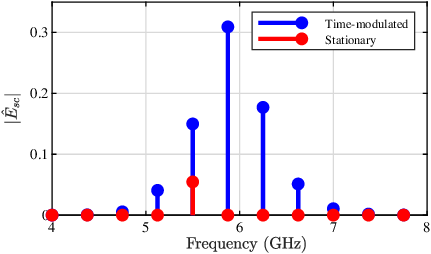}
\caption{Normalized scattered fields from a time-varying EC-SRR via the proposed method for a monochromatic excitation.}\label{fig:Amplification}
\end{figure}

The resonance peaks in Fig.~\ref{fig:Camparison} correspond to the harmonics indicated in the analysis of the previous section, the strongest corresponding to the resonance frequency of the EC-SRR. In the particular problem of Fig.~\ref{fig:Camparison}, harmonics are clearly generated at frequencies $f_{\rm r} \pm n f_{\rm mod}$, with $f_{\rm r} = \omega_{\rm r}/2\pi$, i.e. at the resonance frequency shifted by integer multiples of the modulation frequency. Although the generation is more visible at those frequencies, because of the strength of the EC-SRR resonance, in reality there will be present at every frequency. To better illustrate this behavior, a modulated Gaussian pulse centered at $f_{\rm c} = 5.5$ GHz with a very narrow frequency spectrum is now used, to resemble a monochromatic excitation. 
The same EC-SRR is subsequently investigated under a slow modulation regime, with $f_\text{mod} = f_{\text{c}} / 14.6 = 0.377$ GHz, and a modulation strength of $M = 0.125$.
Keeping the same points $A$ and $B$ for the dipole source and observation locations (Fig.~\ref{fig:simulation_setup}), respectively, the polarizabilities calculated from \eqref{eq:pol} and \eqref{eq:a_expansion} yield the normalized scattered field shown in Fig.~\ref{fig:Amplification}, together with the corresponding results for the unmodulated (stationary) EC-SRR. Some of the generated harmonics exhibit larger amplitudes than the central peak at $f_{\rm c}$, due to their proximity to the resonant frequency $f_{\rm r} = 5.88$ GHz.
Notably, the scattered waves from a modulated EC-SRR are significantly stronger, reaching approximately three times the amplitude of the central scattered frequency obtained without modulation. This enhancement arises because the time-varying capacitance actively pumps energy into the system, effectively acting as an active circuit element.
%
\vspace{-5mm}
\vspace{-3mm}
\section{Parametric amplification}
\vspace{-2mm}
It is worth noting that the gain observed in Fig.~\ref{fig:Amplification} does not yet constitute parametric amplification, but rather demonstrates harmonic generation. On the other hand, parametric amplification requires the amplitude of the electromagnetic fields to increase over successive modulation cycles. This occurs when the modulation frequency satisfies the condition $\omega_{\mathrm{mod}} = 2\omega_0 /n$, $n \in \mathbb{Z}$, with the degenerate case $n = 1$, providing the highest amount of gain for each period \cite{Richards1984}. This behavior can also be interpreted using the Manley–Rowe relations, which establish the theoretical limit on power transfer between the modulation source and the signal for a given frequency ratio \cite{Manley}.
As $n$ increases, the impact of the introduced radiation losses becomes more pronounced, and, thus, observable parametric amplification may be restricted to the degenerate regime \cite{Richards1984}.\vspace{-4mm}
\subsection{Exceptional Points of Degeneracy}\vspace{-1mm}
To identify the operating regimes at which parametric amplification occurs, the time varying resonator is investigated by formulating an eigenvalue problem.
A time-varying capacitance introduces EPDs, which determine the operating conditions for amplification operation of the resonator. EPDs were first demonstrated in parity-time (PT)-symmetric systems, generally requiring at least two coupled resonators, and they were later shown to also exist in time-periodic LC circuits with stepwise capacitance modulation \cite{Kazemi2019,Kazemi2022}. EPDs are known for their high sensitivity to perturbations of the system parameters, arising from the coalescence of two eigenmodes. Consequently, relatively small perturbations of the capacitance can lead to significant parametric amplification in the vicinity of these operating points. In the present work, this framework is extended to a sinusoidally modulated EC-SRR and its respective equivalent LC circuit. First, to analyze the temporal evolution of the system, a state vector is defined as $\mathbf{\Psi}(t)=[q(t)\,\,\,i(t)]^{\rm T}$, where $q$ and $i$ are the charge and the current of the modulated capacitance, respectively. Following the time-modulated circuit theory \cite{Kazemi2019, Richards1984}, 
\begin{equation}
  \frac{\partial }{\partial t} \mathbf{\Psi}(t) = [M_{\rm s}(t)] \mathbf{\Psi}(t) + \mathbf{f}(t).
  \label{fig:steady_state}
\end{equation}
where $[M_{\rm s}(t)]$ is the system matrix and $\mathbf{f}(t)$ is a forcing function that acts on the system. To identify the EPDs, the homogeneous system is considered by setting $\mathbf{f}(t)=0$. The evolution of the system over one modulation period is described by the state-transition matrix $[\Phi(t)]$, as
%
\begin{equation}
\mathbf{\Psi}(t + T_{\rm mod}) = [\Phi(t + T_{\rm mod}, t)] \mathbf{\Psi}(t).
  \label{eq:state_transition1}
\end{equation}
with $T_{\rm mod}$ being the modulation period. 
Modeling the EC-SRR as an equivalent LC circuit, its $2 \times 2$ system matrix is given by
\begin{equation}
  [M_{\rm s}(t)] = \begin{bmatrix} 0 & 1 \\ -\frac{1}{LC_{\rm t}(t)} & 0 \end{bmatrix}.
  \label{fig:system_matrix}
\end{equation}
To numerically evaluate the state-transition matrix, the sinusoidal capacitance modulation is obtained by discretizing one modulation period into $N$ intervals via a staircase function. The number of intervals is chosen such that the solution reaches numerical convergence, thus providing the accuracy required to resolve the EPDs. Each interval has a duration of $T_n = T_{\mathrm{mod}}/N$, so that
\begin{equation}
[\Phi(t + T_{\rm mod}, t)] = \lim_{N \to \infty} \prod_{n=1}^{N} \exp\!\Big\{[M_{\rm s}(t_n)]\, T_n)\Big\}
\label{fig:state_transition2}
\end{equation}
%
As a consequence of the system's time periodicity, the solution to \eqref{eq:state_transition1} can take the form of a Floquet harmonic expansion as,
\begin{equation}
\mathbf{\Psi}(t + T_{\rm mod}) = e^{\mathrm{j} \omega T_{\rm mod}}\, \mathbf{\Psi}(t)
\label{Eq:state_eig}
\end{equation}
thus formulating an eigenvalue problem where its evolution through one period is defined as
\begin{equation}
[\Phi(t + T_{\rm mod}, t)] \mathbf{\Psi}(t) = \lambda_n \mathbf{\Psi}(t),
\label{Eq:eigenproblem}
\end{equation}
with the eigenvalues $\lambda_n = e^{\mathrm{j} \omega_n T_{\rm mod}}$. The evaluation of the system’s eigenvalues is crucial not only for locating the EPDs, but also for defining the operational regimes of the scatterer. 

\begin{figure}[ht]
\centering
\begin{overpic}[width=1\linewidth]{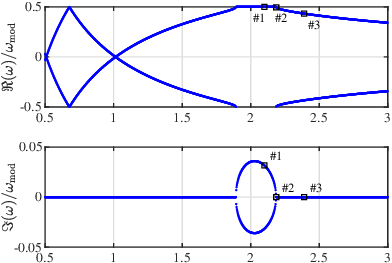}
 \put(11.8,62.5){\fontsize{8}{9.5}\selectfont\bfseries (a)}
 \put(11.8,26.8){\fontsize{8}{9.5}\selectfont\bfseries (b)}
\end{overpic}

\vspace{12pt}

\begin{overpic}[width=1\linewidth]{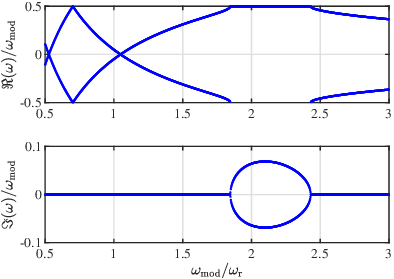}
 \put(11.8,66.8){\fontsize{8}{9.5}\selectfont\bfseries (c)}
 \put(11.8,30.9){\fontsize{8}{9.5}\selectfont\bfseries (d)}
\end{overpic}
\vspace{-2mm}\caption{Dispersion diagrams of the eigenfrequencies, real part (a) and imaginary part (b) for $M = 0.28$, real part (c) and imaginary part (d) for $M = 0.5$.\vspace{-5mm}}
\label{fig:bangap}
\end{figure}

Therefore, the LC parameters of the EC-SRR of Fig.~\ref{fig:scatterer}
are used to solve the eigenvalue problem \eqref{Eq:eigenproblem} for the respective equivalent circuit and thus determine the subsequent dispersion diagrams. Two different modulation strength values are considered, $M = 0.28$ and $M = 0.5$. Fig.~\ref{fig:bangap} shows the two eigenfrequencies solution branches, positioned symmetrically around the center of the Brillouin zone. The emergence of the EPDs is evident at the points where eigenvalues coalesce, resulting in two purely real solutions. 
As expected, the bandgaps open at the boundaries of the Brillouin zone, where $\omega_{\rm mod} = 2\omega_0/n$ \cite{Richards1984,Kazemi2019,Kazemi2022}.
Additionally, Fig.~\ref{fig:bangap} demonstrates that the bandgap’s operational width expands as the modulation strength increases. 
Inside the bandgap the two eigenfrequency solutions are complex and conjugate to each other. The imaginary part of these solutions leads to exponential amplification and attenuation in time, resulting in an unstable system in the absence of losses. Therefore, a larger imaginary part of the eigenfrequencies corresponds to a stronger exponential growth rate. When radiation damping is taken into account, the response can reach a steady, saturated state \cite{Richards1984, Richards1977}, i.e. to an upper limit for the output, that depends on the balance between the pumped power and the power dissipated through radiation losses.\vspace{-5mm}
%
\subsection{Maximum energy transfer}\vspace{-1mm}
%
%
In addition to the EPD-based framework presented in the previous section, we can alternatively evaluate the operational regimes of the scatterer by identifying the conditions for maximum energy transfer from the modulation source to the signal. In the present formulation, this occurs when the matrix governing the induced current in \eqref{eq:Il2} admits a non-trivial solution. 
To simplify the analysis, the modulation frequency is set to its degenerate regime, i.e. $\omega_0 = \omega_{\mathrm{mod}}/2$, where the amplification is expected to be at its maximum. Under this condition, the power of the signal is approximately concentrated around the central frequency $\omega_0$ and the negative first harmonic $\omega_0 - \omega_{\mathrm{mod}}$ \cite{asadchy2022}, provided that the modulation strength stays relatively small. 
Consequently, the induced current in the rings is maximized when
\begin{equation}
  \det \Big\{\mathrm{j} [K] [\Omega]^{-1} \Big\} = 0.
  \label{fig:determinant}
\end{equation}
When retaining only two harmonics, the matrix $[K]$ reduces to a $2\times2$ system.
This can be solved analytically for either the modulation strength in relation to the input's signal frequency, or vice versa. 
First, the matrix $[A]$ in \eqref{eq:Il} is constructed by retaining five harmonics, resulting in a $5\times5$ system, which can be easily inverted due to its tridiagonal structure and, then, only the $\omega_0$ and $\omega_0-\omega_{\mathrm{mod}}$ terms are kept.
Thus, the determinant in \eqref{fig:determinant} becomes 
\begin{gather}
  \det \Big\{\mathrm{j} [K] [\Omega]^{-1} \Big\} = \nonumber \\
  \det \Bigg\{\hspace{-0mm} \mathrm{j}\, Y_M 
   {\small\begin{bmatrix} 
  \omega_0^2 c_{\mathrm{r}} - \frac{16-8M^2}{4-M^2} & 2M \\ 
  2M & \omega_0^2 c_{\mathrm{r}} - (4-M^2) 
  \end{bmatrix}}\hspace{-1mm}
  \begin{bmatrix} 
  -\frac{1}{\omega_0} & 0 \\ 
  0 & \frac{1}{\omega_0} 
  \end{bmatrix}\hspace{-0.8mm}\Bigg\}
  \label{fig:determinant2}
\end{gather}
where
\begin{equation}
  c_{\mathrm{r}} = \frac{L C_{\rm s} (4 - 3M^2)}{2}, \quad Y_M = \frac{2}{C_{\rm s} (4 - 3M^2)}.
  \label{fig:determinant-parameters}
\end{equation}
If \eqref{fig:determinant} and \eqref{fig:determinant2} are solved analytically, the results are four solutions, or 
\begin{subequations}
\label{eq:analytical-solutions-vmega}
\begin{equation}
\begin{split}
  \omega_0 = \pm \omega_{\mathrm{r}} \Biggl( & \frac{-M(M^6 + 16M^4 - 128M^2 + 256)^{1/2}}{2(3M^4 - 16M^2 + 16)} \\
  & + \frac{M^4 - 16M^2 + 32}{2(3M^4 - 16M^2 + 16)} \Biggr)^{1/2}
\end{split}
\label{eq:solution_minus}
\end{equation}
\begin{equation}
\begin{split}
  \omega_0 = \pm \omega_{\mathrm{r}} \Biggl( & \frac{M(M^6 + 16M^4 - 128M^2 + 256)^{1/2}}{2(3M^4 - 16M^2 + 16)} \\
  & + \frac{M^4 - 16M^2 + 32}{2(3M^4 - 16M^2 + 16)} \Biggr)^{1/2}
\end{split}
\label{eq:solution_plus}
\end{equation}

\end{subequations}
of which only two are real.

\begin{figure}[ht]
\centering
\includegraphics[width=0.9\linewidth]{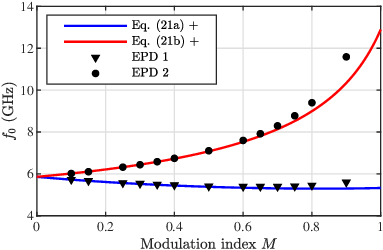}
\vspace{-2mm}\caption{Comparison of the two complementary analyses.}
\label{fig:epdvsmax}
\end{figure}
In Fig.~\ref{fig:epdvsmax}, the real and physically meaningful solutions of \eqref{eq:analytical-solutions-vmega}, $f_0 =\omega_0/2\pi$, are plotted for the modulation strengths $0< M < 1$. It can be observed that two solutions exist around the stationary resonance frequency, $f_{\mathrm{r}} $, and that they progressively diverge as the modulation index increases. Furthermore, these frequencies closely match the EPD frequencies obtained in Section A, indicating that the maximum-energy-transfer condition predicts nearly the same operating regime as the EPD analysis. Small discrepancies become noticeable at higher modulation strengths, where the two-harmonic approximation gradually becomes less accurate.\vspace{-5mm}

\subsection{Forced response and observed Parametric Amplification}\vspace{-2mm}
\begin{figure}[ht]
\centering
\begin{overpic}[width=1\linewidth]{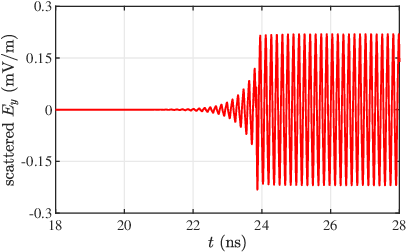}
 \put(14.6,56.5){\fontsize{9.5}{10.5}\selectfont\bfseries (a)}
\end{overpic}
\begin{overpic}[width=1\linewidth]{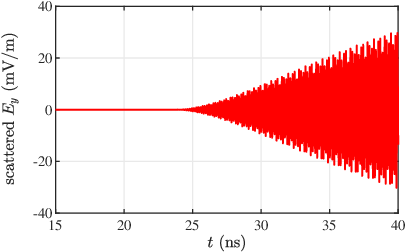}
 \put(14.6,56.6){\fontsize{9.5}{10.5}\selectfont\bfseries (b)}
\end{overpic}
\vspace{-2mm}\caption{Electric scattered field evolution for (a) point \#1, located inside the bandgap, and (b) point \#2, located at the EPD, as marked in the dispersion diagram of Fig.~\ref{fig:bangap}(a).}
\label{fig:transient_response}
\end{figure}
Having defined the state vector in \eqref{fig:steady_state}, the response of an LC circuit to an external excitation can be determined by solving the inhomogeneous Hill equation, providing a more complete understanding of the system's behavior. The complete derivation and the corresponding response are presented in Appendix~\ref{sec:forced}. This derived solution from the equivalent and lossless LC circuit captures the essential features of the system behavior and provides valuable insight into its response under external excitation.
Nevertheless, for the case of realistic scatterers, radiation damping or radiation losses can constrain the response to a high-gain regime rather than allowing unbounded growth \cite{Richards1977}. 
%

Therefore, to demonstrate the temporal evolution of the scattered field from a realistic time-varying EC-SRR, the theoretical model proposed in Section II is used, with an excitation from a plane wave with a finite-duration sinusoidal signal. 
%
%
Additionally, only the degenerate case is considered in this analysis. The response of the scatterer exhibits some dependence on the relative phase between the excitation and the temporal modulation, consistent with the phase sensitive behavior of degenerate parametric amplification \cite{Richards1984, Kovalev2024}. However, this dependence has not been explicitly introduced into the present model, and is beyond the scope of this work. The scattered field is evaluated at a point located in the far field, at an azimuth angle of $135^{\circ}$ and an elevation angle of $45^{\circ}$ with respect to the spherical coordinate system referring to Fig.~\ref{fig:simulation_setup}, ensuring that all polarizability components are excited. Finally, the modulation parameters for the case corresponding to Fig.~\ref{fig:bangap}(a) is considered.
Thus, at the point \#1 of Fig.~\ref{fig:bangap}(a) which is located inside the bandgap, at $f_{\mathrm{mod}} = 12.4$ GHz, of the dispersion diagram, the electric field is exponentially amplified before quickly reaching its steady state (Fig.~\ref{fig:transient_response}(a)). 
The growth observed here is consistent with the exponential behavior predicted by the lossless analysis (Appendix~\ref{sec:forced}), while the finite amplitude reached is in line with the expectation that losses limit the upper achievable wave amplitude \cite{Richards1984}. Indeed it should be stressed that the exponential growth predicted inside the bandgap refers to the lossless case. In the presence of radiation and material losses, sustained amplification is expected only when the parametric gain exceeds the total loss rate, so the instability may be attenuated or not observed at all \cite{Taylor1969, Gunderson1974}.
%

As discussed in previous subsections, the strongest amplified response is observed at the EPD, or, in the case of the parameters of Fig.~\ref{fig:bangap}(a), at the point \#2 where $f_{\mathrm{mod}} = 12.8$~GHz. The corresponding response from the time-varying EC-SRR is shown in Fig.~\ref{fig:transient_response}(b), where the scattered electric field builds up over successive modulation cycles, consistent with the linear growth predicted by the lossless analysis at an EPD (Appendix~\ref{sec:forced}). In particular, at the EPD and for the lossless case, the degenerate Floquet eigenvalue satisfies $|\lambda|=1$ \cite{Kazemi2019, Koutserimpas2020}. The introduction of radiation losses is therefore expected to shift it inside the unit circle, $|\lambda|<1$, so that the growth at the EPD is bounded and the field amplitude is expected, here too, to eventually reach a steady state. Compared to the response obtained at the point \#1 inside the bandgap, a much larger field amplitude is obtained at the EPD. This is consistent with the fact that the maximum-energy-transfer condition $\det\{[K]\}=0$ is satisfied at EPD frequencies (Fig.~\ref{fig:epdvsmax}). For excitation frequencies outside the bandgap, as at the point \#3 in Fig.~\ref{fig:bangap}(a), the lossless eigenfrequencies are purely real and the resulting scattered field remains bounded and oscillatory, analogous to that of the stationary scatterer, and is, therefore, not shown here.\vspace{-5mm}

%
%
%
%
%
%
\section{Conclusion}\vspace{-2mm}
In this paper, a new theoretical model for a time-varying EC-SRR has been presented and validated. 
The model was formulated using the dipolar approximation and the circuit modeling of metamaterial resonators, while the time-modulation of the capacitance of the EC-SRR was inserted in the model via discrete convolution of harmonics. Consequently, excellent agreement is obtained between the theoretical predictions and time-domain numerical simulations. The proposed framework accurately predicts the operating regimes of the scatterer through both the exceptional points of degeneracy and the maximum-energy-transfer condition, providing complementary approaches for characterizing the modulation conditions associated with strong parametric amplification response. Moreover, the significant reduction in computational cost makes the analysis and optimization of time-varying resonators possible. The proposed methodology also addresses a practical challenge, as commercial electromagnetic solvers currently provide only limited capabilities for modeling and analyzing time-varying structures. The equivalent-circuit approach presented here therefore offers an efficient framework for the design of such devices. 

Future work will focus on incorporating realistic material losses and substrate effects into the proposed framework, as these effects are essential for accurately predicting the achievable amplification levels of practical time-varying metasurface unit cells. Additionally, the proposed model can be applied and expanded for other types of popular metamaterial resonators, such as SRRs and ERRs, whose passive equivalent circuit can be determined \cite{marques2003comparative,pushkar2015design}. Finally, the proposed methodology can be readily extended to metasurface arrays for the parametric amplification of transmitted waves, with the time-varying polarizabilities acquired, herein, as the respective unit-cells and with the use on multiple particle interaction theory.\vspace{-5mm}

\begin{acknowledgments}\vspace{-2mm}
The Authors acknowledge the financial support provided by \textit{Agence Nationale de la Recherche} (ANR) through the project \textit{VARSURF} (ANR-26-CE24-0151) under the scheme ANR \textit{Jeunes Chercheuses et Jeunes Chercheurs (JCJC)}.
\end{acknowledgments}
\appendix
\section{Derivation of the polarizabilities of a time-varying EC-SRR}
\label{sec:polariz_deriv}
\vspace{-2mm}
Let us consider the EC-SRR with the orientation given in Fig.\ref{fig:scatterer}(a). Considering, now, a magnetic field perpendicular on the rings, two polarizabilities are excited. The first is the $\alpha_{\rm mm}^{zz}$ which is found through the dipolar magnetic moment of a loop with a radius $r_0$, given by $m_z = \pi r_0^2 I$, and thus: 
\begin{equation}
\mathbf{m}_z =  -\pi^2 r_0^4 [\Omega] [K]^{-1}[\Omega] \mathbf{B}_z^{\text{ext}},
\end{equation}
where the vectors $\mathbf{m}_z$ and $\mathbf{B}_z^{\text{ext}}$ contain the values of the magnetic dipoles and fields along $z$, respectively, for all harmonics. 
The second excited polarizability is the $\alpha_{\rm em}^{yz}$. 
Assuming a uniform distribution of the capacitance over the half surface of the rings, and finding the voltage through Faraday’s law, $\alpha_{\rm em}^{yz}$ is computed through
\begin{align}
\mathbf{p}_y &= 4r_0d_{\text{eff}} \frac{[C_{\text{half-system}}]}{\pi r_0}\, \mathbf{V} \notag  \\
 &= \frac{4d_{\text{eff}}}{\pi} [C_{\text{half-system}}] \left( -\frac{\mathrm{j}}{2} [A]^{-1} [\Omega]^{-1} \mathbf{I}  \right) \\
 &= \mathrm{j}4 d_{\text{eff}} r_0^2 [K]^{-1} [\Omega] \, \mathbf{B}_z^{\text{ext}}\notag
\end{align}
with $[A]$ being the matrix relating the voltage and current harmonic, as explained in Section II.A. Next, considering the electric excitation, the polarizability $\alpha_{\rm me}^{zy}$ is again found from the magnetic dipole moment of a loop as
\begin{equation}
\mathbf{m}_z = - \mathrm{j} 4  r_0^2 d_{\text{eff}} [\Omega][K]^{-1}\mathbf{E}_y^{\text{ext}}.
\end{equation}
Additionally, the electric polarizability $\alpha_{\rm ee}^{yy}$ is found from the charge induced in the rings, which is assumed to depend linearly on the angle. Therefore,
\begin{align}
\mathbf{p}_y &= 4r_0 d_{\rm eff}\, \mathbf{q} = 4r_0 d_{\rm eff} (-4 \frac{d_{\rm eff}}{\pi^2 r} [K]^{-1} \mathbf{E}_y^{\rm ext}) \notag \\
  & = -\frac{16\, d_{\rm eff}^2}{\pi^2} [K]^{-1} \,\mathbf{E}_y^{\rm ext}
\end{align}
Finally the non-resonant electric polarizability in the plane of the rings is approximated with the electric polarizability of a metallic disk with the same size of the EC-SRR, or $\alpha = \varepsilon_0 \frac{16}{3} r_{\rm ext}^3$. Together, these polarizabilities provide all the components required to build the full dipolar polarizability matrix \eqref{moment-polarizabilities} of a time-varying EC-SRR.

\section{Radiation damping}
\label{sec:radiation_damping}
For every lossless scatterer or radiative system, the law of energy conservation requires that
\begin{equation}
P_{\rm ext} = P_{\rm rad},
\label{eq:power_balance}
\end{equation}
where $P_{\rm ext}$ is the external power applied on the scatterer and $P_{\rm rad}$ is the power radiated. 
In terms of externally applied power, the time-varying capacitance, also, pumps energy into the system. This pumped energy is present in the moments calculated through the dipole approximation in Section II.
Assuming a lossless medium the external power is found from \cite{harrington1961time}
\begin{equation}
P_{\rm ext} = \frac{1}{2} \Re \Big\{ \mathbf{J}^* \cdot \mathbf{E} \;+\; \mathbf{M}^* \cdot \mathbf{H} \Big\}.
\label{eq:P_tot}
\end{equation}
For the current density when using the electric dipole it is true with the application of the Fourier Transform that
\begin{equation}
J = \frac{\partial p}{\partial t} \Rightarrow \mathbf{J} = \mathrm{j} \, [\Omega^{'}] \, \mathbf{p},
\label{eq:FTJ}
\end{equation}
where $[\Omega^{'}] = [\Omega]\otimes \mathbb{I}_3$ is the expanded diagonal frequency matrix, constructed from the same harmonic frequencies as $[\Omega]$ in \eqref{eq:Il}, and $\mathbf p$ denotes the calculated electric dipole moments.
The same is done for the magnetic moments, and so the multiplication with the electric field, 
results in the following
\begin{equation}\label{eq:P_all_ext}
\begin{aligned}
P_{\rm ext} &= \frac{1}{2} \Re \Big\{ \mathbf{J}^* \cdot \mathbf{E} \;+\; \mathbf{M}^* \cdot \mathbf{H} \Big\} \\
&= \frac{1}{2} \Re \Big\{ (\, \mathrm{j} [\Omega^{'}] \mathbf{p})^* \cdot \mathbf{E} \;+\; (\,\mathrm{j} [\Omega^{'}] \mu_0 \mathbf{m})^* \cdot \mathbf{H} \Big\} 
\end{aligned} 
\end{equation}
and by using the full polarizability matrix \eqref{eq:a_expansion} and \eqref{moment-polarizabilities}, one arrives at 
\begin{equation}
P_{\rm ext} = \frac{1}{2 \varepsilon_0} \Im \left\{
\begin{bmatrix}
p_{-N}^x \\ p_{-N}^y \\ c^{-1} m_{-N}^z \\ p_{1-N}^x \\ \vdots \\ c_0^{-1} m_{N}^z
\end{bmatrix}^*
[\Omega^{'}] [a]^{-1}
\begin{bmatrix}
p_{-N}^x \\ p_{-N}^y \\ c^{-1} m_{-N}^z \\ p_{1-N}^x \\ \vdots \\ c_0^{-1} m_{N}^z
\end{bmatrix}
\right\}.
\label{eq:P_all_freq}
\end{equation}

The calculation of the radiated power is more straightforward, presented as the sum of all moments at every frequency as,
\begin{equation}
\begin{aligned}
P_{\rm rad} 
  &= \sum_{i} c_0 \frac{k_i^4}{12 \pi \varepsilon_0} (|{p_i}|^2 + |c_0^{-1} m_i|^2),
\end{aligned}
\label{eq:P_rad_all}
\end{equation}
and by changing the series to a matrix multiplication and by using $p_i^2 = p_i^* p_i$, \eqref{eq:P_rad_all} gives
\begin{equation}
\resizebox{0.905\linewidth}{!}{%
$\displaystyle
\hspace{-0.7mm}
\begin{aligned}
\hspace{-0.7mm} &P_{\rm rad} \hspace{-0.7mm} = \hspace{-0.7mm} \frac{c_0}{12 \pi \varepsilon_0}
\hspace{-0.7mm}
[k_{-N}^4 \, \, k_{-N}^4 \, \, k_{-N}^4 \dots \, k_{N}^4]
\hspace{-0.7mm}
\begin{bmatrix}
(p_{-N}^x)^* p_{-N}^x \\
(p_{-N}^y)^* p_{-N}^y \\
 (c_0^{-1} m_{-N}^z)^* c_0^{-1} m_{-N}^z \\
\vdots \\
 (c_0^{-1} m_{N}^z)^* c_0^{-1} m_{N}^z 
\end{bmatrix} \\
\hspace{-0.7mm} &= \hspace{-0.7mm} \frac{c_0}{12 \pi \varepsilon_0}
\hspace{-0.7mm}
\begin{bmatrix}
p_{-N}^x \\ p_{-N}^y \\ c_0^{-1} m_{-N}^z \\ \vdots \\ c_0^{-1} m_{N}^z
\end{bmatrix}^*
\hspace{-0.7mm}
\begin{bmatrix}
k_{-N}^4 & 0 & 0 & \cdots & 0 \\
0 & k_{-N}^4 & 0 & \cdots & 0 \\
0 & 0 & k_{-N}^4 & \cdots & 0 \\
\vdots & \vdots & \vdots & \ddots & \vdots \\
0 & 0 & 0 & \cdots & k_N^4
\end{bmatrix}
\hspace{-0.7mm}
\begin{bmatrix}
p_{-N}^x \\ p_{-N}^y \\ c_0^{-1} m_{-N}^z \\ \vdots \\ c_0^{-1} m_{N}^z
\end{bmatrix}.
\end{aligned}$}
\hspace{-1.85mm}
\label{eq:P_rad_series_all}
\end{equation}
\noindent Finally, equating the two expressions for induced and radiated power in \eqref{eq:P_all_freq} and \eqref{eq:P_rad_series_all}, respectively, \eqref{eq:power_balance} yields

\begin{align}
\Im \bigg\{[\Omega^{'}][a]^{-1}\bigg\} =& \frac{c_0}{6 \pi} [k^4]^{'} \Rightarrow \Im \bigg\{[k]^{'}[a]^{-1}-\frac{\mathrm{j}}{6 \pi} [k^4]^{'}\bigg\} = 0 \notag \\ &\Rightarrow \Im \bigg\{[a]^{-1}-\frac{\mathrm{j}}{6 \pi} [k^{3}]^{'}\bigg\} = 0
\end{align}
\label{eq:ImvmegaAinv}
\noindent Following the same framework as in \cite{sersic2011magnetoelectric} and \cite{albaladejo2010radiative} this leads to \eqref{eq:dumping}.
\section{Forced response}
\label{sec:forced}
\begin{figure}[ht]
\centering
\begin{overpic}[width=1\linewidth]{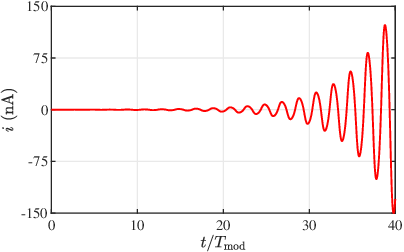}
 \put(13.6,57.5){\fontsize{9.5}{10.5}\selectfont\bfseries (a)}
\end{overpic}
\begin{overpic}[width=1\linewidth]{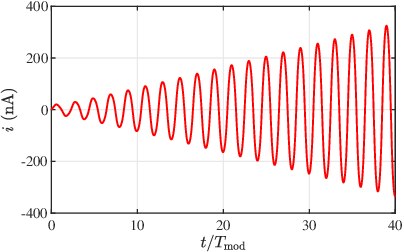}
 \put(13.6,57.5){\fontsize{9.5}{10.5}\selectfont\bfseries (b)}
\end{overpic}
\vspace{-2mm}\caption{Theoretical forced response for (a) point \#1, located inside the bandgap, and (b) point \#2, located at the EPD, as marked in the dispersion diagram of Fig.~\ref{fig:bangap}(a).}
\label{fig:epdvsmax2}
\end{figure}

The response of the system under a forcing function in \eqref{fig:steady_state} can be expressed in terms of the characteristic exponents $\mu_n$, which are related to the eigenfrequencies of \eqref{Eq:eigenproblem} through $\mu_n = j\omega_n$, and the Fourier coefficients of the periodic matrix $[P(t)]$ governing its transient evolution
\cite{Richards1984}. This analysis can provide useful insights into the behavior of the system, particularly regarding the generation of frequency components and the influence of the characteristic exponents, or equivalently the associated eigenfrequencies, on the system's response. The forced state vector evolution in the transient space can be found as \cite{Richards1984}
\begin{equation}
\mathbf{\Psi}(t) \hspace{-0.5mm}=\hspace{-1.1mm}
\sum_{n=-\infty}^{\infty} \sum_{k=-\infty}^{\infty}\hspace{-1mm}
\mathbf{v}_{nk}
e^{\mathrm{j}(\omega_0 + q\omega_{\rm mod})t} \hspace{-0.5mm} - \hspace{-0.3mm} [P(t)]\exp\big\{[\Gamma]t\big\}\mathbf{h}
\label{Eq:PsitF_final}
\end{equation}
\noindent where
\begin{subequations}
\label{Eq:v_and_h}
\begin{align}
\mathbf{v}_{nk} &= \mathbf{d} \sum_{l=1}^{v} \mathbf{Z_l} \frac{P_n P_k}{-\mu_l + \mathrm{j}(\omega_0 + k\omega_{\rm mod})}, \\[10pt]
\mathbf{h} &= \mathbf{d} \sum_{k=-\infty}^{\infty} \sum_{l=1}^{v}  \mathbf{Z_l} P_k \frac{1}{-\mu_l + \mathrm{j}(\omega_0 + k\omega_{\rm mod})}.
\end{align}
\end{subequations}
and 
$\mathbf{Z_l}$, the projections into the eigenspace of $\mu_l$. The vector $\mathbf{d}$ represents the amplitude of the forcing function, as $\mathbf{f}(t) = \mathbf{d}\,e^{\mathrm{j} \omega_0 t}$. Finally $P_n$ and $P_k$ are the Fourier coefficients of the periodic matrices $[P(t)]$ and $[P(t)]^{-1}$ respectively.
These matrices are defined in terms of the state transition matrix and the characteristic exponents through
\begin{equation}
  [P(t)] = [\Phi(t, 0)] \,\, {\rm exp}\,\{ -[\Gamma] t \, \big\}
  \label{Eq:P(t)_richards}
\end{equation}
as $[\Gamma]$ is a constant matrix whose eigenvalues are the characteristics exponents, obtained from the eigenvalue problem in \eqref{Eq:state_eig}. Finally the state transition matrix $[\Phi(t, 0)]$ can be found using the Wronskian and by discretizing the sinusoidal modulation as
\begin{equation}
\hspace{-2mm}
\resizebox{0.905\linewidth}{!}{%
$\displaystyle
\begin{aligned}
[\boldsymbol{\Phi}(t,0)] \hspace{-0.6mm}
&= \hspace{-0.6mm}
\begin{bmatrix}
\cos\!\left(\omega_{i+1}^{\rm r}(t-T_i)\right)
&
\dfrac{1}{\omega_{i+1}^{\rm r}}
\sin\!\left(\omega_{i+1}^{\rm r}(t-T_i)\right)
\\[6pt]
-\omega_{i+1}^{\rm r}
\sin\!\left(\omega_{i+1}^{\rm r}(t-T_i)\right)
&
\cos\!\left(\omega_{i+1}^{\rm r}(t-T_i)\right)
\end{bmatrix}
\\[8pt]
&\quad\times
\prod_{n=1}^{i}
\begin{bmatrix}
\cos(\omega_n^{\rm r}T_n)
&
\dfrac{1}{\omega_n^{\rm r}}
\sin(\omega_n^{\rm r}T_n)
\\[6pt]
-\omega_n^{\rm r}\sin(\omega_n^{\rm r}T_n)
&
\cos(\omega_n^{\rm r}T_n)
\end{bmatrix},
\end{aligned}$}
\label{Eq:State_Transition_Product}
\end{equation}
with $T_i = iT_{\rm n}$ the time of the last discretization, $i$ is the number of completed intervals and $T_{\rm n}$ is the duration of each time step. Furthermore, $\omega_n^{\mathrm r}=1/\sqrt{LC_t((n-1)T_{\rm n})}$ is the resonant frequency at the beginning of each time step. The first matrix accounts for the evolution over the remaining part of the $(i+1)$-th interval, whereas the product accounts for the evolution over the $i$ completed intervals.
Based on the above analysis, it can be concluded that the solution to this equation is periodic only under commensurate modulation, i.e., when $\omega_{\rm mod}=2\omega_0/n$. When evaluating the forced response at operating points \#1 and \#2 in Fig.~\ref{fig:bangap} (a), the theoretical LC-circuit model, predicts linear amplification at the EPD, shown in Fig.~\ref{fig:epdvsmax2} (b), whereas exponential growth is observed inside the bandgap, as shown in Fig.~\ref{fig:epdvsmax2} (a). In the latter case, the current amplitude increases rapidly within fewer than ten signal periods, clearly revealing the inherent instability of the system.
Although the theoretical LC-circuit model does not account for radiation damping and therefore predicts unbounded growth, the full-wave simulations show that radiation losses bound the response of the physical scatterer.

\clearpage


\bibliographystyle{IEEEtran}
\bibliography{bibfile}

\end{document}